\documentclass[final,5p,times,twocolumn]{elsarticle}
 \biboptions{comma,sort&compress}

\usepackage{graphicx}
\usepackage{here}
\usepackage{subfigure}
\usepackage{color}

\usepackage{times}
\usepackage{latexsym}
\usepackage{graphicx}
\usepackage{subfigure}
\usepackage{epsfig}

\newcommand{\bcl}{\begin{center}}
\newcommand{\ecl}{\end{center}}

\usepackage{ecrc}

\volume{00}

\firstpage{1}

\journalname{Journal of Subatomic Particles and Cosmology}

\runauth{}

\jid{jspc}

\jnltitlelogo{Journal of Subatomic Particles and Cosmology}

\usepackage{amssymb}

\def\nin{\noindent}
\def\beq{\begin{equation}}
\def\eeq{\end{equation}}
\def\bea{\begin{eqnarray}}
\def\eea{\end{eqnarray}}
\def\nnb{\nonumber}
\def\la{\langle}
\def\ra{\rangle}
\def\ga{\left(}
\def\dr{\right)}

\def\MeV{\nobreak\,\mbox{MeV}}
\def\GeV{\nobreak\,\mbox{GeV}}

\def\GGG{\la G^3 \ra}

\begin{document}

\begin{frontmatter}

\title{$J^P = 2^{+}$ light hybrid meson from QCD Laplace sum rules at NLO\,$^*$}   
  \cortext[cor0]{Talk given at 29th International Conference in Quantum Chromodynamics (QCD 26),  20 - 24th july 2026, Montpellier - FR and 16th High-Energy Physics International Conference (HEPMAD26 - 25th Anniversary), 26 - 31 October 2026, Antananarivo - MDG}
 
\author[label1]{J. Ho}
\address[label1]{Department of Physics, Dordt University, Sioux Center, Iowa, 51250, USA}
\ead{jason.ho@dordt.edu}  
  
\author[label2]{R.T. Kleiv}
\address[label2]{Department of Physical Sciences (Physics), Thompson Rivers University, Kamloops, BC, V2C 0C8, Canada}
\ead {rkleiv@tru.ca}
   
\author[label3]{S. Li}
\address[label3]{Institut f\"{u}r Kernphysik, Johannes Gutenberg - Universit\"{a}t Mainz, Mainz, D-55128, Germany}
\ead{siyuan.li@uni-mainz.de}

\author[label4,label5]{S. Narison}
\address[label4]{Laboratoire Univers et Particules de Montpellier, CNRS-IN2P3, Case 070, Place Eug\`{e}ne Bataillon, Montpellier, 34095, France}
\ead{snarison@yahoo.fr}

\author[label5]{D. Rabetiarivony\fnref{fn1}}
\address[label5]{Institute of High-Energy Physics (iHEPMAD), Univ. Ankatso, Madagascar}
\fntext[fn1]{Corresponding author}
\ead{rd.bidds@gmail.com}

\author[label6]{T.G. Steele}
\address[label6]{Department of Physics and Engineering Physics, University of Saskatchewan, Saskatoon, SK, S7N 5E2, Canada}
\ead{tom.steele@usask.ca}

\pagestyle{myheadings}
\markright{ }
\begin{abstract}
We investigate the light tensor hybrid meson in the framework of QCD Laplace sum rules (LSR), where the Next-to-Leading Order (NLO) perturbative (PT) correction is included. We evaluate the Lowest Order (LO) non-perturbative (NP) contributions up to dimension $d=6$ and the NLO leading-log. terms due to the QCD condensates in the chiral limit. Our predicted mass $M_{2^+}=2038\pm 190 \MeV $ and coupling $f_{2^+}= 10.5 \pm 2.9 \MeV $ suggest a large hybrid $\bar{q}qg$ component of $f_2(1950)$ and $f'_2(2030)$. We also provide a first estimation of the two-point function at zero momentum at NLO: $\Pi_{qg}(0)= (2.41 \pm 0.43)\times 10^{-4} \GeV^6 $ which could be checked from lattice QCD or low-energy theorems (LET).
\end{abstract}


\end{frontmatter}

\section{Introduction}
In this paper, based on the original works in Ref.\,\cite{HYB2p}, we study the spectrum of the $J^P=2^+$ tensor hybrid meson using the relativistic QCD Laplace sum rules\,\cite{SNLSR,SNR,BELLa,BELLb,BERT}.

\nin To explain the data\,\cite{pdg}, the $2^+$ light tensor state has been assigned to different configurations in the literature. In the framework of QCD spectral sum rules (QSSR)\,\cite{SVZa,SVZb,SNB1,SNB2,PAS,RRY}, the $2^+$ gluonium have been studied in Refs.\,\cite{SNB2,NSVZ,SNTG1,SNTG2,LNSR}, the tensor $\bar{q}q$ meson in Ref.\,\cite{BSN} and the mixing of gluonium and $\bar{q}q$ meson in Ref.\,\cite{BBSN}.\\
In this work, we estimate the mass and coupling of the light tensor hybrid meson using LSR at NLO of PT and including in the expression of the QCD spectral function, up to $ \GGG $, the NLO leading-logarithm contributions of the QCD condensates in the chiral limit. We evaluate also the value of the topological charge $\Pi_{qg}(0)$ and study its effect in the determination of the mass and coupling. In this paper, we focus on the LSR analysis and its implications for the phenomenological side. The details on the calculation of the NLO PT and NP contributions to the correlation function are discussed by R. T. Kleiv in Ref.\,\cite{KLEIV}.
\section{The Laplace sum rule}
We shall work with the finite energy version of the QCD Laplace sum rules and their ratios:
\bea
\hspace*{-0.2cm} {\cal L}^c_{0,1}(\tau,\nu)&=&\int_{t_{>}}^{t_c} dt~t^{(0,1)}~e^{-t\tau}\frac{1}{\pi} \mbox{Im}~\psi_{qg}(t,\nu)~;\nnb \\
 {\cal R}^c_{10}(\tau)&=&\frac{{\cal L}^c_{1}} {{\cal L}^c_0}=\frac{\int_{t_{>}}^{t_c} dt~t~e^{-t\tau}\frac{1}{\pi} \mbox{Im}~\psi_{qg}(t,\nu)}{\int_{t_{>}}^{t_c} dt~e^{-t\tau}\frac{1}{\pi} \mbox{Im}~\psi_{qg}(t,\nu)},
\label{eq:lsr}
\eea
where $t_c$ is the threshold of the "QCD Continuum". The spectral function will be parametrized using the Minimal Duality Ansatz (MDA):
\beq
\hspace*{-0.75cm}\frac{1}{\pi}{\rm Im}\,\psi_{qg}(t)\hspace*{-0.1cm}=\hspace*{-0.1cm} 2f_{2^+}^2 M_{2^+}^2\delta (t-M_{2^+}^2)+\theta \ga t-t_c\dr``QCD~continuum",
\label{eq:mda}
\eeq
where we assume that above the "QCD continuum threshold" the spectral function smears all radial excitation contributions. Within a such parametrization, one has:
\bea
{\cal R}^c_{10}\simeq M^2_{h}.
\eea
The lowest moment ${\cal L}^c_0$ is obtained by taking the second $Q^2$-derivative of the two point function:
\bea
&\hspace*{-0.5cm} \psi_{qg}^{\mu\nu\rho\sigma}(q^2)\equiv i\int d^4x \,e^{iqx}\la 0 \vert J^{\mu\nu}_{qg}(x) \ga J^{\rho\sigma}_{qg}\dr^\dagger(0)\vert 0\ra\nnb\\
&=\ga P^{\mu\nu\rho\sigma}\equiv \tilde\eta^{\mu\rho}\tilde\eta^{\nu\sigma}+\tilde\eta^{\mu\sigma}\tilde\eta^{\nu\rho}-\frac{2}{n-1}\tilde\eta^{\mu\nu}\tilde\eta^{\rho\sigma}\dr \psi_{qg}(q^2),
\label{eq:2-point}
\eea
built from the hybrid tensor current:
\beq
\hspace*{-0.5cm}J^{\mu\nu}_{qg}(x)=g_s \bar u_i^\gamma\sigma^{\mu\alpha}_{ij} G^a_{\alpha\nu} \frac{\lambda^a_{\gamma\delta}}{2} d_j^\delta~, 
\label{eq:current}
\eeq
with
\beq
\tilde\eta^{\mu\nu} \equiv q^2g^{\mu\nu}-q^\mu q^\nu \,,\quad P_{\mu\nu\rho\sigma} P^{\mu\nu\rho\sigma}=2(n^2-n-2)q^8,
\label{eq:proj}
\eeq
where $g_s$ is the QCD coupling; $\sigma_{\mu,\nu}\equiv \frac{1}{2}[\gamma_\mu, \gamma_{\nu}]$ where $\gamma_{\mu}$ and $\gamma_{\nu}$ are the Dirac matrices; $G^a_{\mu\nu}$ is the gluon field strength tensor; $\lambda^a$ is the color matrix; $g_{\mu\nu}$ is the tensor metric and $n=4+2\epsilon$ is the space-time dimension.

\nin Then, the second moment ${\cal L}^c_1$ is obtained by taking the $\tau$-derivative of the moment ${\cal L}^c_0$.
\section{The light tensor hybrid meson at LO}
Here and in the following, we shall use the QCD parameters quoted in Table\,1 of Ref.\,\cite{HYB2p}.
\subsection{The Laplace sum rule of the lowest moment}
\begin{figure}[hbt]
\vspace*{-0.25cm}
\begin{center}
\includegraphics[width=8cm]{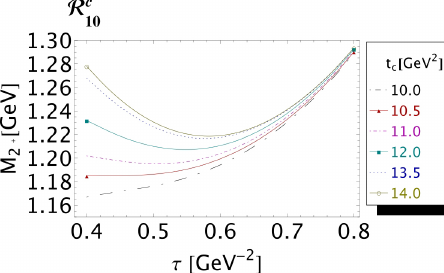}
\includegraphics[width=8cm]{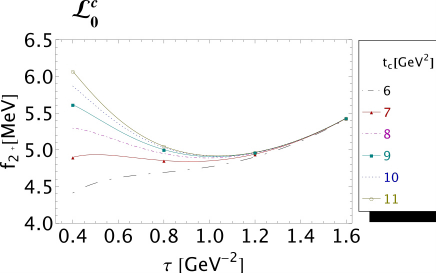}
\vspace*{-0.25cm}
\caption{\footnotesize  $\tau$-behaviour of the $2^{++}$ hybrid meson mass and coupling for different values of $t_c$ at LO}
\label{fig:h2p-lo}
\end{center}
\end{figure}

We study the $\tau$ and $t_c$ behaviours of the mass from ${\cal R}^c_{10}$ and the lowest moment ${\cal L}^c_0$. The analysis is shown in Fig.\,\ref{fig:h2p-lo}.

\nin We extract the optimal value at the $\tau$-stability point. To be conservative, we consider as optimal result the values obtained in the range of $t_c$ from the beginning of $\tau$-stability to the one where $t_c$-stability is reached. For the mass (resp. coupling), we obtain at the $\tau$-stability point $\tau \simeq 0.6\GeV^{-2}$ (resp. $\tau \simeq 1\GeV^{-2}$):
\bea 
\hspace*{-1cm}M_{2^+} &=& (1195\sim 1219)\,{\rm MeV}\,\, \,\rightarrowtail \, t_c=(11\sim 14)~{\rm GeV^2},\nnb\\
f_{2^+}&=&(4.85\sim 4.93) \, {\rm MeV} \, \,\rightarrowtail \,   t_c=(7\sim 11)~{\rm GeV^2}.
\label{eq:res0}
\eea
We consider as a central value the optimal values of the mass and coupling obtained simultaneously around $t_c=11\GeV^2$ and consider the deviation from this central value as the systematics of the approach.
\subsection{The Laplace sum rule of the higher moments}
\label{sub:hm-lo}
\begin{figure}[hbt]
\vspace*{-0.25cm}
\begin{center}
\includegraphics[width=8.5cm]{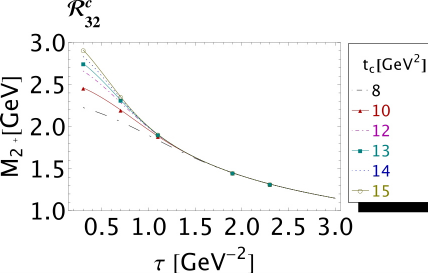}
\includegraphics[width=8cm]{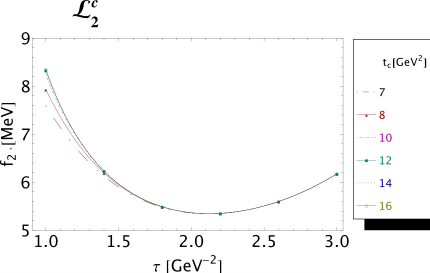}
\vspace*{-0.25cm}
\caption{\footnotesize  $\tau$-behaviour of the $2^{++}$ hybrid meson mass and coupling for different values of $t_c$ from ${\cal L}^c_2$ and ${\cal R}^c_{32}$ at LO.}
\label{fig:h2p-fhlo}
\end{center}
\end{figure}

We study the behaviour of the higher moment ${\cal L}^{c}_{n}~~(n=1,2,3)$ and their ratios: ${\cal R}^c_{21}, {\cal R}^c_{31}, {\cal R}^c_{32}$ versus the external parameter $\tau$ and the QCD continuum threshold $t_c$. The shape of the different curves is shown in Fig.\,\ref{fig:h2p-fhlo}. Unlike in the case of ${\cal R}^c_{10}$ the analysis of the mass from the ratios of different higher moments is not conclusive, as they do not show a clear $\tau$-stability. Using the value of the mass obtained in Eq.\,\ref{eq:res0}, the moments of higher order present a $\tau$-minimum. In the case of ${\cal L}^2_c$ the minimum in $\tau$ is located around $2\GeV^{-2}$ at which we deduce:
\bea 
f_{2^+}&=&(5.23\sim 5.35) \, {\rm MeV} \, \,\rightarrowtail \,   t_c=(4.5\sim 7)~{\rm GeV^2}.
\label{eq:res0-hm}
\eea
\section{The light tensor hybrid meson at NLO}
We redo the previous analysis by adding the $\alpha_s$ correction.
\subsection{Ground state mass and coupling from ${\cal R}^c_{10}$ and ${\cal L}^c_0$}
\begin{figure}[hbt]
\vspace*{-0.25cm}
\begin{center}
\includegraphics[width=8cm]{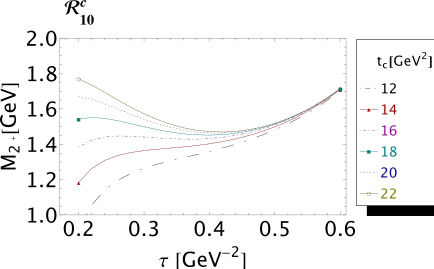}
\includegraphics[width=8cm]{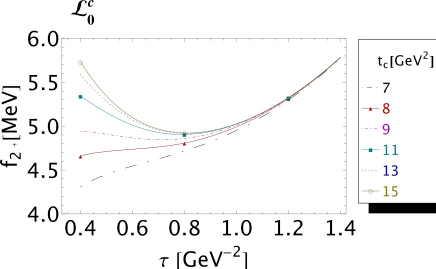}
\vspace*{-0.25cm}
\caption{\footnotesize  $\tau$-behaviour of the $2^{++}$ hybrid meson mass and coupling for different values of $t_c$ at NLO}
\label{fig:h2p-nlo}
\end{center}
\end{figure}

As shown in Fig.\,\ref{fig:h2p-nlo} the $\tau$-minimum of the mass (resp. coupling) is obtained around $\tau\simeq 0.4\GeV^{-2}$ (resp. $\tau\simeq 0.8\GeV^{-2}$) where we deduce:
\bea 
\hspace*{-1cm}M_{2^+} &=& (1393\sim 1469)\,{\rm MeV}\,\, \,\rightarrowtail \, t_c=(14\sim 22)~{\rm GeV^2},\nnb\\
f_{2^+}&=&(4.85\sim 4.92) \, {\rm MeV} \, \,\rightarrowtail \,   t_c=(9\sim 16)~{\rm GeV^2}.
\label{eq:res1}
\eea
The NLO corrections increase the value of the mass by about $200\,\MeV$ while the coupling is unaffected, which indicates a good convergence of the PT series. 
\subsection{Ground state mass and coupling from higher moments}
The shape of the curves is similar to the case of ${\cal L}^c_2$ and ${\cal R}^c_{32}$ in Section\,\ref{sub:hm-lo}. The moment ${\cal L}^c_2$ presents a minimum in $\tau$ around $\tau\simeq 0.8\GeV^{-2}$ at which we extract:
\bea 
\hspace*{-0.5cm} f_{2^+}&=&(12.86\sim 13.51) \, {\rm MeV} \, \,\rightarrowtail \,   t_c=(8\sim 16)~{\rm GeV^2}.
\label{eq:res1-hm}
\eea
This result is about $2.4$ times higher than the one obtained in Eq.\,\ref{eq:res0-hm}, which indicates that the NLO correction is huge for the moments of higher order. This behaviour is due to the contributions of gluon and four-quark condensates which are missing at LO. One can remark also that the discrepancy between the estimated values of the coupling obtained from ${\cal L}^c_0$ in Eq.\,\ref{eq:res1} and from ${\cal L}^c_2$ in Eq.\,\ref{eq:res1-hm} is quite large (about $9\,\MeV$), which is not the case at LO.
\section{The $2^{++}$ hybrid topological charge}
\begin{figure}[hbt]
\vspace*{-0.25cm}
\begin{center}
\includegraphics[width=8cm]{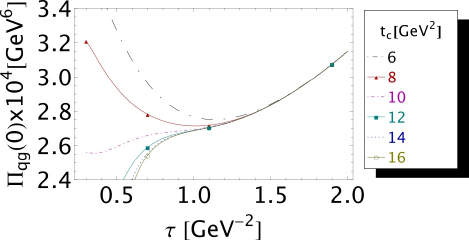}
\vspace*{-0.25cm}
\caption{\footnotesize  $\tau$-behaviour of $\Pi_{qg}(0)$ for different values of $t_c$ at NLO}
\label{fig:pi0}
\end{center}
\end{figure}

Following Refs.\,\cite{SNTG1,SNTG2,SNV1,SNV2,SNSV1,SNSV2,SNP0}, we evaluate the topological charge $\Pi_{qg}(0)$ at NLO. Using ${\cal L}^c_1$ and neglecting $\Pi'_{qg}(0)$ the expression for the sum rule becomes:
\beq
\Pi_{qg}(0)= 2f_{2^+}^2 M_{2^+}^4\,e^{-M_{2^+}^2\tau}-{\cal L}^c_1(\tau)\vert_{\rm QCD}. 
\eeq
The analysis is shown in Fig.\,\ref{fig:pi0} where one can see that the sum rule for $\Pi_{qg}(0)$ presents a clear $\tau$-stability around $\tau\simeq (1.0\sim 1.1)\GeV^{-2}$ for $t_c= (6\sim 16)\GeV^2$. One obtain:
\beq
\Pi_{qg}(0)\simeq 2.72\times 10^{-4}\,\GeV^6.
\label{eq:pi0}
\eeq
\section{Improvement of NLO results}
\begin{figure}[hbt]
\vspace*{-0.25cm}
\begin{center}
\includegraphics[width=8cm]{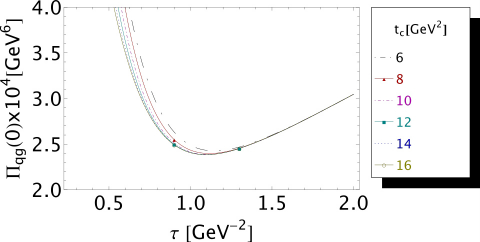}
\vspace*{-0.25cm}
\caption{\footnotesize  $\tau$-behaviour of $\Pi_{qg}(0)$ for different values of $t_c$ from the 3rd iteration}
\label{fig:pi0-imp}
\end{center}
\end{figure}

\begin{figure}[hbt]
\vspace*{-0.25cm}
\begin{center}
\includegraphics[width=8cm]{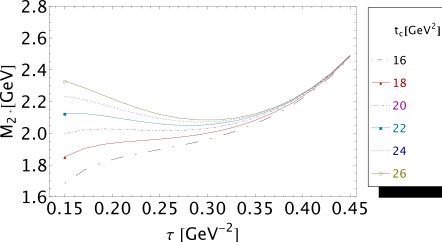}
\includegraphics[width=8cm]{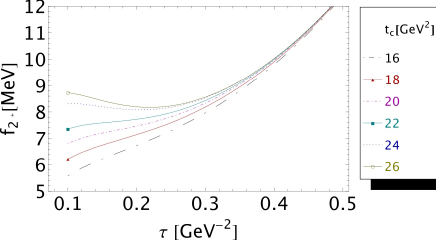}
\vspace*{-0.25cm}
\caption{\footnotesize  $\tau$-behaviour of the mass and coupling from ${\cal R}^c_{10}$ and ${\cal L}^c_0$ for different values of $t_c$ from the 3rd iteration.}
\label{fig:h2p-imp}
\end{center}
\end{figure}

We improve the previous NLO results and study the effect of the topological charge in the estimations of the mass and coupling. In so doing, we include $\Pi_{qg}(0)$ into the lowest moment expression and use an iterative procedure. The modified sum rule reads:
\beq
{\cal L}^c_0+\tau \Pi_{qg}(0)= 2f_{2^+}^2 M_{2^+}^4\,e^{-M_{2^+}^2\tau}. 
\eeq
In the first step, we use as input the value of $\Pi_{qg}(0)$ obtained in Eq.\,\ref{eq:pi0} and extract the set $(f_{2^+},\,M_{2^+})$. Then, we use the new value of $M_{2^+}$ and the new mean value of $f_{2^+}$ obtained from ${\cal L}^c_0$ and ${\cal L}^c_2$ to extract a new value of $\Pi_{qg}(0)$. We repeat the procedure and find that $f_{2^+},~M_{2^+}$ and $\Pi_{qg}(0)$ stabilize at the third step. The analysis from the third iteration is shown in Figs.\,\ref{fig:h2p-imp} and \ref{fig:pi0-imp}. We deduce the improved values of the mass, coupling and topological charge:
\bea 
\hspace*{-1cm}M_{2^+} &=& 2038(190)\,\MeV,\nnb\\
\la f_{2^+}\ra &=&10.47(2.87)\,\MeV,\nnb\\
\Pi_{qg}(0)&=& (2.41\pm 0.43)\times 10^{-4}\,\GeV^6,
\label{eq:resfin}
\eea
where $\la f_{2^+}\ra$ is the mean value of $f_{2^+}$ from ${\cal L}^c_0$ and ${\cal L}^c_2$.
\section{Comments and conclusion}
\nin - The inclusion of the NLO corrections and the topological charge $\Pi_{qg}(0)$ in the sum rules shifts the position of $\tau$-minimas from $(0.6\sim 1)\,\GeV^{-2}$ to about $0.3\,\GeV^{-2}$ where the convergence of the OPE is more pronounced.\\
- The topological charge $\Pi_{qg}(0)$ reduces the discrepancy between the values of $f_{2^+}$ from the lowest ${\cal L}^c_0$ and higher ${\cal L}^c_2$ moments. This result indicates that the contribution of $\Pi_{qg}(0)$ for the $2^{++}$ channel is significant compared to the one of the scalar and vector channels, which are negligible\,\cite{BDY1,BDY2}.\\
- Compared to the estimated ground state mass of Ref.\,\cite{TSC}, our final result is smaller of about $400\,\MeV$. Our analysis differs by the choice of the interpolating current and the inclusion of NLO PT corrections and NLO leading-logarithm corrections of the NP contributions in the chiral limit. Our estimated mass and coupling are also obtained by taking into account the effect of the two-point function at zero momentum $\Pi_{qg}(0)$.\\
- Our predictions for the mass and coupling (quite small compared to $f_{\pi}$) suggest a large hybrid $\bar{q}gq$ component of the experimental candidates $f_2(1950)$ and $f'_{2}(2030)$ quoted by PDG\,\cite{pdg}.

\end{document}